# How Stable Are the Baselines? A Reproducibility and Generalization Audit of YOLO Detectors on SCB-Dataset3-S

Tryfon Sivenas

*Email: sivenastrif@primedu.uoa.gr. Address: Department of Pedagogy and Primary Education, National and Kapodistrian University of Athens, Greece. ORCID: 0000-0002-4253-716X*

**Abstract**

Automatic detection of student behaviour with YOLO-family detectors is an active strand of multimodal learning analytics, in which new models are usually reported to outperform a baseline by 2 to 5 points after a single training run. This study examines how reliable the baselines, and the behaviour counts derived from them, are on SCB-Dataset3-S. Six YOLO models were each trained with five seeds, on the split distributed with the dataset and on a recording-level split (60 runs). On the distributed split, a model varied by up to 1.75 mAP50 points across seeds, and the ranking of the nano models changed between seeds. Judging by file names, all validation images come from recordings that also appear in training. On separate recordings, mAP50 fell by 7.7 to 8.6 points in all six models. Of 25 published baselines, 23 were below our weakest run on the distributed split and 24 above our best run on the recording-level split. Behaviour counts were unstable: two runs of the same model disagreed on the number of raised hands in about one third of the images, and the instability persisted at all four confidence thresholds examined. We propose a reporting protocol for classroom behaviour detection studies.

**Notes for Practice**

- What is already known: automatic detection of student behaviour in classroom video is proposed as a source of engagement indicators, and dozens of studies report improved YOLO models on public datasets such as SCB-Dataset3.
- What this paper adds: with 60 controlled training runs, we show that, judging by file names, the split distributed with SCB-Dataset3-S evaluates models on recordings that also appear in training, that the same models lose 15% to 16% of their mAP50-95 on new recordings, that a single model varies by up to 1.75 points across seeds, and that published baselines do not agree with what the same models achieve under default settings.
- Implications for practice: anyone choosing a model for a classroom analytics system should not rely on a single reported mAP value. Evaluation on classrooms that are absent from training, means and variability from several runs and full reporting of settings are needed. Per-image counts change with the seed, so indicators built on them need checking before use.

**Keywords**

Classroom behaviour detection, YOLO, reproducibility, seed variance, data leakage, multimodal learning analytics, SCB-Dataset3

## 1. Introduction

Observing student behaviour in the classroom is traditionally time-consuming and depends on the observer. Multimodal learning analytics proposed early on that sensors and video could record engagement indicators in physical learning spaces (Blikstein & Worsley, 2016; Ochoa, 2022). Systems such as EduSense showed that automatic analysis of classroom video can work at scale (Ahuja et al., 2019), and earlier work used body movement and posture as signs of attention (Raca & Dillenbourg, 2013).

Over the last three years the field has been dominated by YOLO-family object detectors. The release of SCB-Dataset3 (Yang & Wang, 2023) provided, for the first time, a free set of classroom images with annotated behaviours, and a literature of “improved” models grew quickly around it. The typical study adds an attention mechanism or a new loss function to a YOLO model and reports a gain of 2 to 5 mAP50 points over the original model.

The machine learning literature has shown that such differences must be read with care. Network performance changes with the random seed, the order of the data and non-deterministic GPU operations (Bouthillier et al., 2021; Picard, 2021). When the baseline is not trained with the same care as the proposed model, the improvement may come from the comparison rather than the method (Lipton & Steinhardt, 2019; Melis et al., 2018; Musgrave et al., 2020). Leakage between training and test data is another known source of overestimation (Kapoor & Narayanan, 2023).

For learning analytics and educational robotics the issue is not only technical. If a system intended for schools is chosen on the basis of an improvement that does not replicate, or of a score obtained on recordings that also appear in training, teachers and researchers will draw conclusions about student engagement from a tool that is no better than its plain version and may work worse in their own classroom. This study examines how stable the baselines are on SCB-Dataset3-S, the subset of SCB-Dataset3 with the most published comparisons. There are five research questions.

RQ1. How stable are the performance and the relative ranking of six widely used YOLO models on SCB-Dataset3-S when only the random seed changes?

RQ2. How far do published baseline values deviate from those obtained with the same models under a common protocol, and which differences between study protocols limit their comparability?

RQ3. How much image overlap is there between the training and validation sets of SCB-Dataset3-S, and how do detection metrics change when the flagged images are excluded?

RQ4. How stable are per-image behaviour counts across repeated runs of the same model, and how far do they deviate from the available annotations?

RQ5. How do the performance and the ranking of the models change when validation uses recordings that do not appear in the training set?

# 2. Related Work

## 2.1. Classroom behaviour detection as learning analytics

Multimodal learning analytics treats classroom video as a data trace from which indications of participation and attention can be derived (Blikstein & Worsley, 2016; Ochoa, 2022). Early attempts relied on hand-crafted motion features (Raca & Dillenbourg, 2013) and later on systems that combined pose estimation, head orientation and hand detection (Ahuja et al., 2019). The shift to one-stage detectors made real-time analysis feasible on simple hardware, which explains the widespread adoption of the YOLO family.

SCB-Dataset3 was released with two subsets: SCB-Dataset3-S, with 5,015 images from school classrooms and three behaviours, and SCB-Dataset3-U, with university classrooms and six behaviours (Yang & Wang, 2023). The 3-S subset is distributed with a ready split into training and validation sets. Since 2024, dozens of studies have used 3-S as a benchmark for new architectures (Guo et al., 2026; Han et al., 2025; Lu et al., 2025; Sheng et al., 2025; Xu et al., 2026; Zhao et al., 2026; Zhou et al., 2025).

## 2.2. Computer vision in educational robotics and drones

Detectors in education are also used outside fixed classroom cameras, for example with educational drones, where teachers work with ready-made tools and default settings. In a study with in-service teachers, drones were programmed and flown through ready-made mobile applications that participants judged easy to use (Sivenas & Koutromanos, 2022). This is why the models in the present study are trained with the library defaults, the condition under which an education researcher would use a detector in practice.

## 2.3. Variance and reproducibility in machine learning

The reliability of comparisons in machine learning has been studied extensively. Gundersen and Kjensmo (2018) showed that most artificial intelligence papers do not document method, data and code well enough to be reproduced. Bouthillier et al. (2021) quantified the sources of variance in a benchmark and proposed comparing distributions rather than single results. Picard (2021) showed, over thousands of runs, that the choice of seed alone can shift a network’s accuracy beyond differences that are usually published as progress.

In natural language processing, Melis et al. (2018) found that older architectures, properly tuned, outperformed newer ones that had been published as improvements. Musgrave et al. (2020) reached the same conclusion for metric learning and attributed the appearance of progress to unequal comparison conditions. Dodge et al. (2019) proposed reporting expected performance as a function of the computational budget, and the NeurIPS reproducibility programme introduced checklists for declaring seeds, splits and settings (Pineau et al., 2021). Kapoor and Narayanan (2023) documented data leakage as a systematic cause of overestimation in sciences that use machine learning.

## 2.4. The gap

Controlling for variance is not unknown in the field. Chen et al. (2025) trained each model ten times with different seeds on the full six-class SCB-Dataset3 and reported means and standard deviations. Lin et al. (2026), also on the full dataset, grouped images by source recording, checked near-identical images with perceptual hashing, used three seeds and five-fold cross-validation, and retrained four earlier architectures under a common protocol. In their retraining, SCB-YOLO outperformed YOLO11n by 2.7 points (85.0 versus 82.3), which shows that a published improvement can replicate. Both studies aim at a new architecture.

What is missing is an audit of the baseline itself on SCB-Dataset3-S, the subset on which most nano-model comparisons are published. None of the 3-S studies we examined reports multiple runs on this subset. We found no study that systematically compares published baseline values with each other and with a common protocol, nor one that checks how performance on 3-S changes when validation uses recordings that are absent from training. The present study addresses this gap. It does not propose an architecture; it examines how reliable the benchmark is against which progress is measured.

# 3. Method

## 3.1. Dataset

We used SCB-Dataset3-S as distributed by the creators’ official repository (archive 5k_HRW_yolo_Dataset_jpg), with the split contained in the archive: 3,989 training images and 1,026 validation images. These numbers differ from the 4,012 and 1,003 reported by Guo et al. (2026) for the same dataset. The classes are hand-raising, reading and writing. All metrics refer to the validation set, as in the published studies. To check overlap, we compared all images of the two sets in two ways: byte-level matching of files (MD5) and a 64-bit perceptual difference hash with a Hamming distance of up to 4. File names have seven digits, and the first four are shared by consecutive frames of the same capture. We used this prefix as a recording identifier (122 recordings). By this criterion, 117 of the 122 recordings have images in both sets of the distributed split, and all 1,026 validation images come from recordings that also appear in training.

## 3.2. Models and settings

Six models were examined, those that appear most often as baselines in the 3-S literature: four nano models (YOLOv8n, YOLOv10n, YOLO11n and YOLO12n) and two small models (YOLOv8s and YOLO11s). All were trained with the Ultralytics library, version 8.4.249 (Jocher et al., 2023), and PyTorch 2.16 on a single NVIDIA RTX 4090 GPU. Settings were shared by all models: 100 epochs, image size $640 \times 640$, batch size 16, COCO-pretrained weights, deterministic mode and all other parameters at the library defaults. No hyperparameter tuning was done, so that each model represents the baseline as a researcher would use it without extra effort.

## 3.3. Design

Each model was trained five times, with random seeds 0 to 4, and evaluated with the weights of its best epoch. The seed was the only parameter that changed. Runs were ordered with the seed in the outer loop, so that all models completed one seed before the next began. Precision, recall, mAP50 and mAP50-95 were recorded, together with the number of parameters and the inference time. Mean, standard deviation and range were computed for each model. Code and result files are openly available at https://github.com/tryfonsivenas/scb-yolo-audit.

Two further analyses were run on the saved weights of the 30 runs, without new training. In the first, each model was re-evaluated on a filtered validation subset of 927 images, from which the 99 images that the overlap check found identical or near-identical to training images were removed. The best-epoch weights had been selected on the original validation set. In the second, each model predicted all 1,026 validation images at a confidence threshold of 0.25, and the number of detections per behaviour was recorded for each image. For each behaviour we computed the mean absolute error and the mean signed deviation from the number of annotations per image. Agreement between runs of the same model was measured pairwise: five seeds give ten pairs per model, and for each pair we computed the share of images with a different count, the mean absolute difference in counts and the share of images where the decision whether the behaviour is present changes. The mean of the ten pairs is reported. The comparison concerns counts, not box matching. The same analysis was repeated on the filtered subset of 927 images.

## 3.4. Collection of published baselines

Published values were collected from OpenAlex on 20 December 2026. We included studies citing SCB-Dataset or SCB-Dataset3, together with three targeted searches. Of 232 records, 94 concerned classroom behaviour detection with YOLO models. Of these, 12 state in the abstract that they use SCB-Dataset3-S. From the full text we extracted, for each study, the data split, epochs, image size, batch size, use of pretrained weights, number of runs and the mAP values of every baseline and of the proposed model. One further study (Zhang et al., 2026) was identified from the full text, because it names the dataset SCB-Dataset3 but describes the 5,015 images and three classes of 3-S. Extraction was completed for seven of the 13 studies. For the other six it was not completed, for reasons such as value tables given only as images, access limited to the abstract, or use of 3-S only as an additional generalization set. Not all 94 records were checked in full text, so studies that use 3-S without stating it in the abstract may be missing.

The proposed models of these studies are presented descriptively only, with their reported performance, parameter count and training conditions. They are not matched one to one with our models, and we do not test whether each reported improvement replicates, because that would require retraining the proposed architectures.

## 3.5. Recording-level split

For RQ5, the 5,015 images were pooled and split again so that no recording appears in both sets. Images were grouped by recording, and groups were merged whenever two of their images were identical (MD5) or near-identical (difference hash, Hamming distance up to 8, a broader similarity criterion than the limit of 4 used in the overlap check, so that the split is more conservative). This produced 84 groups. The largest, with 2,001 images from 24 recordings, was kept in training. Whole groups were assigned to training or validation, and from 2,000 random assignments we kept the one closest to 20% of the images and 20% of each behaviour.

The new split has 4,016 training images and 999 validation images (19.9%) from 35 groups. Validation contains 2,224 hand-raising, 1,569 reading and 756 writing annotations, that is 19.8%, 14.5% and 20.1% of each behaviour. Only 205 of the 999 validation images were also in the validation set of the distributed split. Checks found no shared recordings, no identical files and no near-identical pairs (distance up to 8) between the two sets. The same six models were trained with the same settings and the same five seeds, in 30 further runs. Differences between models were tested with paired t-tests across seeds and Holm correction for the 15 comparisons.

# 4. Results

## 4.1. Seed variance (RQ1)

All 30 runs on the distributed split were completed. Table 1 gives the results per model. The standard deviation of mAP50 ranged from 0.32 (YOLOv10n) to 0.72 (YOLO12n). The gap between the best and worst run of the same model reached 1.75 points for YOLO12n and 1.70 for YOLOv8s. The ranking of the two small models was stable: YOLO11s was first and YOLOv8s second in all five seeds. Among the four nano models, which differed by 1.17 points in their means, the ranking was unstable (Kendall’s $W = 0.40$; at seed 0, YOLO11n and YOLOv8n tied at 72.07). YOLOv10n outperformed YOLOv8n and YOLO11n in all five seeds, but YOLO12n was first in two seeds and last in one, and the pair YOLOv8n and YOLO11n swapped places from seed to seed. A study with a single run could therefore report YOLO12n as either the best or the worst nano model.

**Table 1.** Performance on the SCB-Dataset3-S validation set, distributed split, five seeds per model

| Model | Parameters (M) | mAP50 M (SD) | mAP50 range | mAP50-95 M (SD) | Inference (ms) |
| --- | --- | --- | --- | --- | --- |
| YOLOv8n | 3.14 | 71.88 (0.43) | 71.38 to 72.51 | 54.02 (0.24) | 0.67 |
| YOLOv10n | 2.74 | 72.86 (0.32) | 72.48 to 73.19 | 55.08 (0.25) | 0.70 |
| YOLO11n | 2.61 | 71.69 (0.48) | 70.95 to 72.07 | 53.87 (0.43) | 0.66 |
| YOLO12n | 2.58 | 72.12 (0.72) | 71.07 to 72.82 | 54.44 (0.38) | 0.86 |
| YOLOv8s | 11.14 | 74.38 (0.63) | 73.34 to 75.04 | 57.29 (0.23) | 0.99 |
| YOLO11s | 9.43 | 75.53 (0.33) | 75.08 to 75.94 | 58.13 (0.27) | 1.02 |

## 4.2. Published baselines (RQ2)

The seven studies with complete extraction differed in every parameter that affects the result. Only one explicitly stated the official split. Two made their own 4:1 split and one a random 8:1:1 split. Epochs ranged from 100 to 300, batch size from 4 to 32, and one study used $800 \times 800$ images. Two studies trained without pretrained weights (Sheng et al., 2025; Zhang et al., 2026), and one took its baseline values from an earlier publication instead of measuring them. Zhang et al. (2026) write that the dataset has no official split, built their own with a fixed seed and trained for 300 epochs. No study reported more than one run on 3-S.

Despite the larger number of epochs, the published baselines were systematically lower than ours (Table 2). Of the 25 values, 23 were below the worst of our five runs of the same model and 24 below their mean, with a median signed difference of 2.88 points (our mean minus the published value). None exceeded our best run. For YOLO11n the published values ranged from 66.2 to 70.6, whereas our lowest was 70.95. In four of the 25 values the study does not state the model size, and they were recorded as nano. Section 4.4 gives the same figures without these four values and with the filtered validation set (Table 5).

**Table 2.** Published baselines (mAP50) and our range on the distributed split

| Model | Published values | Our range | Below our minimum |
| --- | --- | --- | --- |
| YOLOv8n | 67.8, 68.1, 69.0, 70.0, 70.6 | 71.38 to 72.51 | 5 of 5 |
| YOLOv10n | 66.7, 68.4, 68.5, 69.0 | 72.48 to 73.19 | 4 of 4 |
| YOLO11n | 66.2, 68.1, 68.7*, 69.2, 70.6 | 70.95 to 72.07 | 5 of 5 |
| YOLO12n | 59.6, 67.9, 68.8, 70.1 | 71.07 to 72.82 | 4 of 4 |
| YOLOv8s | 72.1, 72.64, 72.8, 74.0 | 73.34 to 75.04 | 3 of 4 |
| YOLO11s | 73.40, 73.5, 75.9 | 75.08 to 75.94 | 2 of 3 |

*** The study reports “YOLOv11” without a size and the value was recorded as nano. Three further nano values in the table were also reported without a size; Table 5 repeats the comparison without all four.**

## 4.3. The proposed models of the studies

Table 3 presents the seven proposed models descriptively. Their reported mAP50 ranged from 71.8 to 76.5 and their parameter count from 3.9 to 46.75 million. For an order-of-magnitude comparison, the means of our six unmodified models ranged from 71.69 to 75.53. Five of the seven proposed models report a value lower than the mean of the unmodified YOLO11s (75.53, with 9.43 million parameters). The two that exceed it (76.0 and 76.5) have 46.75 and 22.3 million parameters. These values are not directly comparable with ours, because they come from different splits, epochs and image sizes, and they do not show whether the reported improvements replicate.

**Table 3.** Proposed models of the studies on SCB-Dataset3-S, as reported

| Study | Proposed model | mAP50 | Parameters (M) | Training conditions as stated |
| --- | --- | --- | --- | --- |
| Guo et al. (2026) | SCB-YOLO | 71.8 | 4.3 | official split, 300 epochs, batch 32 |
| Zhang et al. (2026) | HARM-YOLO11n | 72.2 | 4.4 | own split, 300 epochs, no pretraining, batch 16 |
| Han et al. (2025) | WAD-YOLOv8n | 73.6 | 3.9 | random 8:1:1 split, 200 epochs, batch 4 |
| Zhao et al. (2026) | YOLO-APPA | 73.9 | 5.6 | own 4:1 split, 300 epochs, batch 8 |
| Xu et al. (2026) | ODER-HSFNet | 74.65 | 12.74 | 250 epochs, 640 × 640 images, batch 32; split and pretraining not stated |
| Zhou et al. (2025) | CSSA-YOLO | 76.0 | 46.75 | 100 epochs, 800 × 800 images, batch 16 |
| Sheng et al. (2025) | Improved YOLOv8s | 76.5 | 22.3 | own 4:1 split, 300 epochs, no pretraining, batch 8 |

## 4.4. Overlap between training and validation (RQ3)

Of the 1,026 validation images, 28 (2.7%) also exist as identical files in the training set, in 38 pairs. Another 71 validation images have at least one near-identical image in training, so 99 validation images (9.6%) are affected in total. In 94% of the near-identical pairs the two files share the same name prefix, which points to consecutive frames of the same recording. Within the training set we found 66 duplicate files and within the validation set 5. The finding agrees with Huang and Gao (2026), who reported 36 identical pairs in the wider SCB-Dataset3.

Excluding the 99 images was followed by a drop in mAP50 in all 30 runs, of 0.95 to 1.65 points (mean 1.28). mAP50-95 fell by 1.05 to 1.63 points (mean 1.34). The mean drop per model ranged from 1.15 to 1.41 points (Table 4), that is 1.8 to 3.7 times the seed standard deviation of the same model. This comparison is descriptive. All runs are evaluated on the same images, so the 30 drops are not 30 independent pieces of evidence. To check whether the drop simply reflects the changed composition of the set, each model was also evaluated under two control conditions. When only the 28 images that exist as identical files in training were removed, mAP50 fell in all 30 runs, by 0.89 points on average (0.67 to 1.05). When 99 random unflagged images with the same behaviour composition were removed ten times, mAP50 rose by 0.26 points on average (from a drop of 0.60 to a gain of 1.22) and fell in only 66 of the 300 evaluations. In all 30 runs, removing the flagged images lowered mAP50 more than any of the ten random removals. The drop is therefore not explained by the change in composition. The design does not rule out that the flagged images also differ in difficulty, which is why the models were retrained on a recording-level split (Section 4.6). Moreover, visual inspection of pairs at Hamming distances of 7 and 8 showed images of the same scene that the check with a limit of 4 had missed, so the 99 images are a lower bound on the overlap. The ranking stayed almost the same: YOLO11s was first in all five seeds, YOLOv8s second in four, and agreement on the ranking of the nano models remained low (Kendall's $W = 0.46$, without ties).

Table 5 repeats the RQ2 comparison with the two evaluation sets and the two criteria. With the filtered set, the published baselines below our minimum were 16 of 25 and below our mean 21 of 25, with a median signed difference of 1.51 points, while two values exceeded our best run. Without the four values of undeclared model size, the median signed difference fell to 0.98. The direction of the finding holds in every version, but its size shrinks noticeably. The published values were measured on validation sets that were not checked for overlap, so the comparison with the filtered set is the strictest test of our finding.

**Table 4.** mAP50 on the full and the filtered validation set (mean of five seeds)

| Model | Full (1,026 images) | Filtered (927 images), M (SD) | Range on filtered | Difference |
| --- | --- | --- | --- | --- |
| YOLOv8n | 71.88 | 70.51 (0.46) | 69.94 to 71.20 | −1.37 |
| YOLOv10n | 72.86 | 71.69 (0.38) | 71.17 to 72.05 | −1.17 |
| YOLO11n | 71.69 | 70.28 (0.54) | 69.52 to 70.93 | −1.41 |
| YOLO12n | 72.12 | 70.82 (0.69) | 70.00 to 71.62 | −1.30 |
| YOLOv8s | 74.38 | 73.08 (0.72) | 71.90 to 73.84 | −1.30 |
| YOLO11s | 75.53 | 74.38 (0.51) | 73.53 to 74.83 | −1.15 |

**Table 5.** Published baselines against our values, by evaluation set and criterion

| Our values from | Published values | Below our minimum | Below our mean | Median signed difference (our mean minus published) |
| --- | --- | --- | --- | --- |
| Full validation set | 25 | 23 | 24 | 2.88 |
| Full, without the 4 values of undeclared size | 21 | 19 | 20 | 2.28 |
| Filtered set (927 images) | 25 | 16 | 21 | 1.51 |
| Filtered, without the 4 values of undeclared size | 21 | 12 | 17 | 0.98 |

## 4.5. Stability of per-image indicators (RQ4)

A learning analytics system does not use mAP but counts, for example how many students raise a hand in a frame. Table 6 shows how far these counts deviate from the annotations and how well they agree across runs of the same model. At a threshold of 0.25, every model in every run produced more detections than there are annotated behaviours: by 2.8% to 9.0% for hand-raising, 20.2% to 36.0% for reading and 6.6% to 32.7% for writing. We did not check whether part of the difference is due to students who were not annotated.

Two runs of the same model gave a different number of raised hands in 32% to 36% of the images, a different reading count in 30% to 32% and a different writing count in 15% to 17%. When all five runs are considered together, at least one disagreement occurred in 53% to 60% of the images for hand-raising. The decision whether at least one raised hand is present in the image differed between two runs in 2.7% to 3.7% of the images, and in at least one of the five runs in 5.5% to 7.8%.

Each behaviour showed a different form of instability. Hand-raising had the most frequent disagreement between runs but the smallest deviation from the annotations. Reading had the largest systematic deviation from the annotations. Writing had the rarest disagreement per image but the largest relative change in the total count, up to 26.2% of the annotations across seeds of the same model. YOLO11s, which had the highest mAP50, was first in all five seeds and had a mAP50 standard deviation of only 0.33, produced between 729 and 908 writing detections depending on the seed, against 684 annotations. Descriptively, the standard deviation of the total count across seeds of the same model (36 detections for hand-raising, 80 for reading and 51 for writing) was larger than the standard deviation of the means of the six models (13, 56 and 23 respectively).

On the filtered subset of 927 images the results were essentially the same: disagreement per pair of runs was 33% to 37% for hand-raising, 29% to 31% for reading and 15% to 16% for writing, and the deviation of the total from the annotations was 3.6% to 10.0%, 19.6% to 35.6% and 6.0% to 33.0% respectively. The instability of counts is therefore not due to the images flagged by the overlap check.

**Table 6.** Counts per behaviour on the 1,026 validation images (threshold 0.25). Each cell gives the range across the six models

| Measure | Hand-raising | Reading | Writing |
| --- | --- | --- | --- |
| Annotations | 2,310 | 2,433 | 684 |
| Deviation of total count from annotations (30 runs) | +2.8% to +9.0% | +20.2% to +36.0% | +6.6% to +32.7% |
| Mean absolute error per image | 0.53 to 0.60 | 1.05 to 1.21 | 0.39 to 0.46 |
| Mean signed deviation per image | +0.11 to +0.14 | +0.64 to +0.78 | +0.10 to +0.16 |
| Images with a different count per pair of runs | 32.2% to 35.8% | 30.1% to 31.8% | 15.1% to 16.5% |
| Mean absolute count difference per pair of runs | 0.43 to 0.47 | 0.58 to 0.63 | 0.26 to 0.29 |
| Images where presence of the behaviour changes per pair of runs | 2.7% to 3.7% | 5.2% to 6.6% | 4.8% to 5.9% |
| Images with at least one disagreement across five runs | 52.9% to 59.8% | 41.8% to 44.9% | 23.1% to 24.8% |
| Images with a difference of 2 or more across five runs | 23.0% to 26.0% | 28.6% to 31.5% | 12.5% to 13.9% |
| Range of total count across seeds (% of annotations) | 1.4% to 5.7% | 4.6% to 12.8% | 12.0% to 26.2% |

Table 7 and Figure 1 repeat the main count measures at four confidence thresholds, from the saved weights of the same 30 runs. The direction of the deviation from the annotations depended on the threshold: at 0.15 all six models overcounted every behaviour, while at 0.50 they undercounted all three. The instability across seeds did not disappear at any threshold. The range of the writing count across seeds of the same model was 8.2% to 28.4% of the annotations, depending on model and threshold, and the five runs disagreed on the hand-raising count in 47% to 66% of the images.

**Table 7.** Count measures at four confidence thresholds on the 1,026 validation images. Each cell gives the range across the six models

| Threshold | Measure | Hand-raising | Reading | Writing |
| --- | --- | --- | --- | --- |
| 0.15 | Deviation of mean total count from annotations | +17.9% to +24.6% | +44.1% to +56.0% | +27.5% to +42.4% |
| 0.15 | Range of total count across seeds (% of annotations) | 2.3% to 9.4% | 6.0% to 18.2% | 12.1% to 28.4% |
| 0.15 | Images with at least one disagreement across five runs | 61.1% to 66.3% | 46.0% to 49.8% | 25.0% to 28.0% |
| 0.25 | Deviation of mean total count from annotations | +4.9% to +6.4% | +26.8% to +32.8% | +15.6% to +24.3% |
| 0.25 | Range of total count across seeds (% of annotations) | 1.4% to 5.7% | 4.6% to 12.8% | 12.0% to 26.2% |
| 0.25 | Images with at least one disagreement across five runs | 52.9% to 59.8% | 41.8% to 44.9% | 23.1% to 24.8% |
| 0.35 | Deviation of mean total count from annotations | −5.7% to −3.2% | +10.5% to +14.4% | +1.0% to +7.9% |
| 0.35 | Range of total count across seeds (% of annotations) | 2.2% to 5.8% | 4.9% to 10.3% | 8.2% to 24.1% |
| 0.35 | Images with at least one disagreement across five runs | 48.6% to 54.1% | 39.4% to 42.3% | 21.1% to 22.5% |
| 0.50 | Deviation of mean total count from annotations | −19.6% to −13.1% | −12.5% to −3.7% | −22.4% to −11.1% |
| 0.50 | Range of total count across seeds (% of annotations) | 1.3% to 6.2% | 5.4% to 11.3% | 8.5% to 20.3% |
| 0.50 | Images with at least one disagreement across five | 46.7% to 50.5% | 36.2% to 39.0% | 18.6% to 20.2% |

| | | |
| --- | --- | --- |
| | runs | |

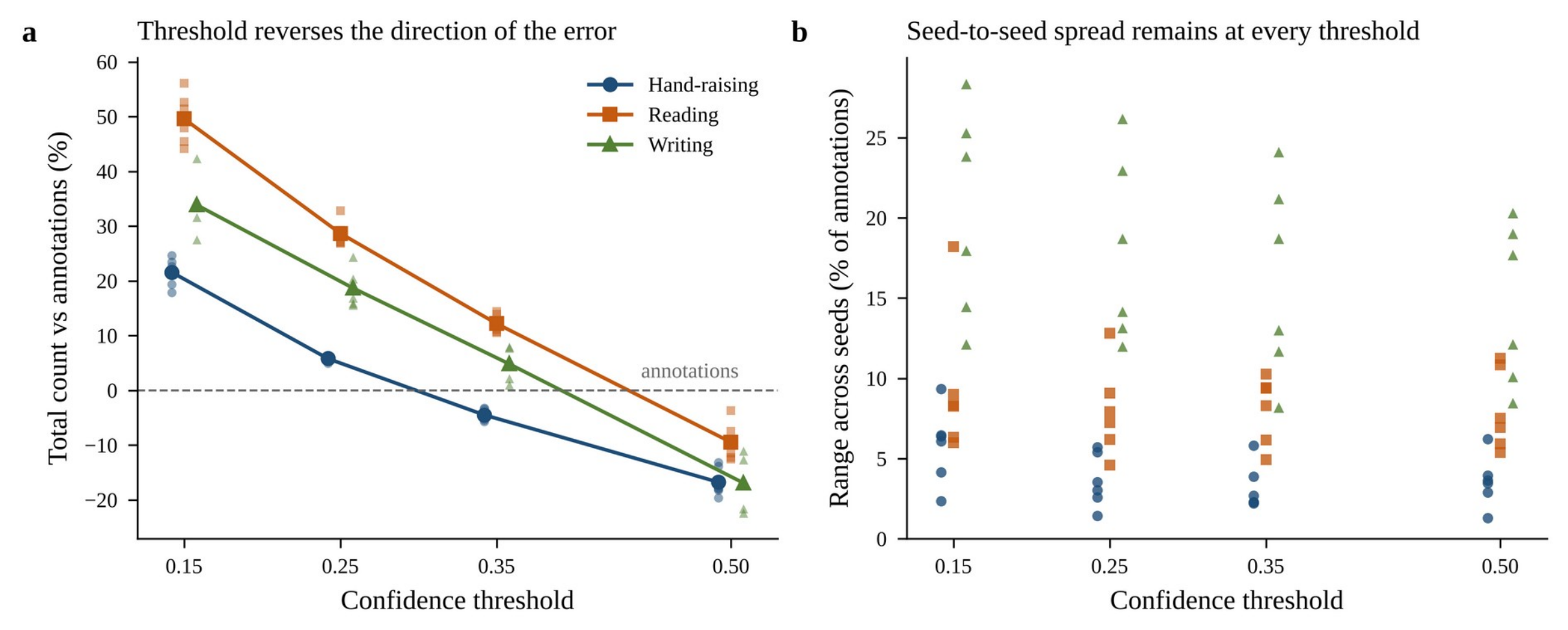

**Figure 1.** Behaviour counts of the 30 distributed-split runs at four confidence thresholds. (a) Deviation of the total count from the annotations; small markers are the mean of each model over five seeds and lines the mean of the six models. (b) Range of the total count across the five seeds of each model.

## 4.6. Validation on new recordings (RQ5)

All 30 runs on the recording-level split were completed. Compared with the distributed split, mAP50 fell in all six models by 7.72 to 8.60 points (10.7% to 12.0%) and mAP50-95 by 8.30 to 8.81 points (15.0% to 16.3%) (Table 8, Figure 2). Across the 30 matched runs, with the same model and the same seed, the drop in mAP50 ranged from 6.54 to 9.50 points, far above the seed range on either split.

To separate the effect of the training set from that of the validation images, all 60 runs were also evaluated on the 205 images that belong to the validation set of both splits. On these identical images, the models trained on the recording-level split, whose training set contains none of their recordings, scored lower than those trained on the distributed split in all 30 matched runs, by 4.69 mAP50 points on average (1.33 to 7.92) and by 4.31 mAP50-95 points. About half of the drop on the full sets therefore remains when the evaluation images are held constant; the rest reflects the different difficulty of the new validation images.

The drop was not the same for the three behaviours. Hand-raising AP50 fell by 10.25 points on average (from 81.28 to 84.53 down to 70.40 to 74.26) and reading by 14.87 (from 73.81 to 76.26 down to 58.39 to 62.12). Writing AP50 stayed practically the same (mean change +0.14; 59.91 to 65.80 versus 59.96 to 65.53). The two results must be read together. The new split changes the validation images, not only the overlap, and it contains proportionally fewer reading annotations.

Seed variance stayed small (mAP50 standard deviation 0.16 to 0.48, range up to 1.22 points). The two small models were above all nano models in every seed (lowest small 65.74, highest nano 64.95), and YOLO11s was first in all five seeds. The ranking of the nano models was more stable than on the distributed split (Kendall’s $W = 0.81$ versus 0.40) but not the same. YOLO12n was first in three seeds and YOLOv10n in the other two, and the differences between YOLO12n and YOLOv10n and between YOLO11n and YOLOv8n were not significant after Holm correction ($p = .66$). By mean mAP50-95, the order of the six models was the same on both splits.

On the recording-level split the picture of Table 2 is reversed. Of the 25 published baselines, 24 were above our best run of the same model; the only exception was the value of 59.6 for YOLO12n. The published values therefore lie between our two estimates.

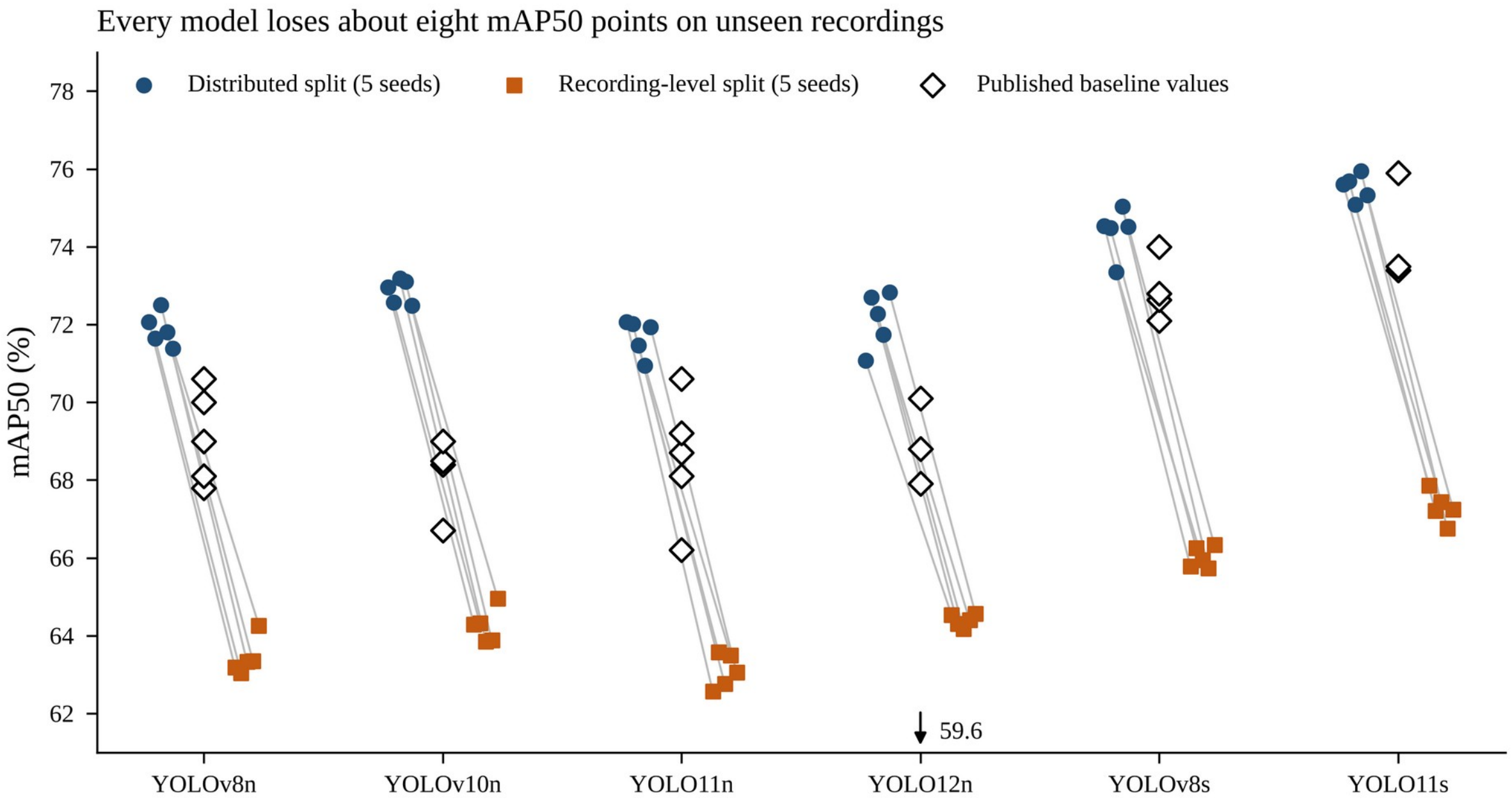

**Figure 2.** mAP50 of every run on the distributed split and on the recording-level split, with the published baseline values for the same models. Lines join the two runs of the same model and seed. One published YOLO12n value (59.6) lies below the axis.

**Table 8.** Performance on the distributed split and on the recording-level split (five seeds per model)

| Model | mAP50 distributed, M (SD) | mAP50 recording-level, M (SD) | Range recording-level | mAP50-95 distributed | mAP50-95 recording-level | Change in mAP50-95 |
|---|---|---|---|---|---|---|
| YOLOv8n | 71.88 (0.43) | 63.43 (0.48) | 63.04 to 64.26 | 54.02 | 45.70 | −15.4% |
| YOLOv10n | 72.86 (0.32) | 64.26 (0.45) | 63.85 to 64.95 | 55.08 | 46.50 | −15.6% |
| YOLO11n | 71.69 (0.48) | 63.09 (0.44) | 62.57 to 63.57 | 53.87 | 45.11 | −16.3% |
| YOLO12n | 72.12 (0.72) | 64.40 (0.16) | 64.17 to 64.57 | 54.44 | 46.14 | −15.2% |
| YOLOv8s | 74.38 (0.63) | 66.01 (0.27) | 65.74 to 66.33 | 57.29 | 48.48 | −15.4% |
| YOLO11s | 75.53 (0.33) | 67.30 (0.40) | 66.76 to 67.86 | 58.13 | 49.41 | −15.0% |

# 5. Discussion

The same model, with the same settings, varied by up to 1.75 mAP50 points depending on the seed. The improvements reported by the studies we examined are larger, from 2.5 to 5.5 points, so our data do not show that they are due to training randomness. They do show that a difference of 1 to 2 points from a single run is not enough to support a conclusion, as Bouthillier et al. (2021) and Picard (2021) have shown for general benchmarks. The five-seed range is a descriptive quantity, not a confidence interval.

The most important finding for learning analytics is the distance between the two splits. In the split distributed with SCB-Dataset3-S, every validation image comes from a recording that also appears in training. Judging by file names, the values it yields therefore describe how well a model recognizes behaviours in recordings that also appear in training and that may share classrooms, students and camera angles with it. A system installed in a new school is in the opposite position. When validation used unseen recordings, the same models lost 7.7 to 8.6 mAP50 points, a distance larger than any improvement reported by the 3-S studies we examined (2.5 to 5.5 points). The finding agrees with what has been documented about leakage in other sciences (Kapoor & Narayanan, 2023) and with the choice of Lin et al. (2026) to group the full SCB-Dataset3 by recording.

The drop is not due only to exact copies. Excluding the 99 images flagged by the overlap check cost about 1.3 points, a small part of the total distance. The rest is attributable to the fact that images of the same recording share room, students, lighting and angle, but also to differences in difficulty between recordings, which our design does not separate. The per-behaviour picture shows that dependence on familiar scenes is not uniform: hand-raising and reading fell by 10 and 15 points, while writing, already the hardest class, did not change. An engagement indicator based on reading would therefore be much less reliable in a new classroom than the published mAP suggests.

A second finding concerns the baselines. The published values for the same models were almost always lower than what we obtained with the library defaults and 100 epochs. The difference is not explained by more training, since most studies trained for 200 or 300 epochs. Possible explanations are the different splits, training without pretrained weights, very small batch sizes and values carried over from earlier studies. We cannot tell which holds in each case, because we did not train the models on the studies’ own splits. What the comparison does show is how much the split alone matters: on the distributed split, 23 of the 25 published values were below our worst run, whereas on the recording-level split 24 of the 25 were above our best run. Without a common evaluation protocol, published values cannot show whether the field is progressing (Lipton & Steinhardt, 2019; Melis et al., 2018).

The third finding is that the conditions of the studies do not allow direct comparison between them. With three different splits, epochs from 100 to 300 and two image sizes, the ranking of methods in the 3-S literature has no clear meaning. A 2026 study also found identical images between training and validation in the wider SCB-Dataset3 (Huang & Gao, 2026), and our check confirmed this for 3-S.

The composition of the validation set deserves at least as much attention as the seed. Excluding the 99 images was followed by a mean drop of 1.28 mAP50 points, two to four times the seed standard deviation and comparable to several of the improvements reported in the literature. The drop is compatible with information leaking from training (Kapoor & Narayanan, 2023), but our design does not isolate it from differences in the difficulty of the excluded images. For comparisons between studies the consequence is the same either way: when each study builds its own split, the composition of the validation set and the degree of overlap are unknown, and differences of the order of one point cannot be attributed to the architecture.

A further finding for learning analytics concerns the indicators. High detection accuracy does not guarantee stable behaviour indicators. YOLO11s had the highest mAP50, was first in all five seeds and had one of the lowest seed variances, and yet its total number of writing detections differed by 179 between two runs, on the same images and with the same threshold. Two runs of the same model disagreed on the number of raised hands in about one third of the images. For an education researcher, such a magnitude is more directly interpretable than a difference of half a mAP point: an engagement indicator built on these counts inherits their instability. The three behaviours were not unstable in the same way. For hand-raising the problem was disagreement per image, for reading the systematic deviation from the annotations and for writing the change in the total count. An indicator that aggregates at lesson level is therefore exposed to a different error from one read frame by frame. The instability did not depend on the confidence threshold (Table 7). From 0.15 to 0.50 the direction of the deviation from the annotations reversed, from overcounting to undercounting, but the writing count of the same model still varied across seeds by 8% to 28% of the annotations.

The consequences are practical. A school or researcher who wants to measure participation in class does not necessarily need a specialized model: the mean of an unmodified YOLO11s with default settings was higher than the reported value of five of the seven proposed models we examined, with the caveat that conditions differ. More important than the choice of architecture is whether the model was evaluated in classrooms like the one where it will be used. This shifts attention from the architecture to what is measured, with what validated meaning for learning and with what guarantees for students’ privacy.

The results concern fixed classroom cameras and do not generalize to images from a drone camera, where viewpoint and motion differ. The same variance and generalization audit on classroom images from an educational drone is the next step of this research.

We propose six minimum reporting items for every classroom behaviour detection study: (a) mean and variability from at least three seeds for both the baseline and the proposed model, (b) use of a checked split by recording or by classroom, so that no scene appears in both sets, with the file lists of each set published, (c) training of the baseline in the same pipeline as the proposed model instead of carrying over values, (d) declaration of pretrained weights, epochs, image size and batch size, (e) a check for duplicates between the sets, and (f) release of code and result files. When the detector is intended for indicators, we add a seventh: error and variability of per-image counts, with a declared confidence threshold.

# 6. Limitations

First, the comparison with published values is not made under identical conditions, since most studies used their own split. This is, however, also one of the findings: the comparability that a public benchmark is supposed to provide does not exist in practice. Second, we examined six models, one dataset and one setting of 100 epochs, and we do not know whether the variance would be the same with more epochs. Third, five seeds per model give a conservative estimate of the range. Fourth, only one recording-level split was made. The drop we measured includes the difficulty of the particular validation recordings, although about half of it remained on the 205 images common to both validation sets; grouped cross-validation would show this. In addition, the file-name prefix was used as a recording identifier without confirmation from the dataset creators. Fifth, the count analysis compares counts rather than matched boxes and concerns only the distributed split. In addition, the best epoch was selected on the same validation set on which performance is reported, so all values are estimates on data that were also used for checkpoint selection. Sixth, extraction was completed for seven of the 13 studies on 3-S, and studies on the full SCB-Dataset3 already report multiple seeds (Chen et al., 2025; Lin et al., 2026), so the practice we propose is not unknown in the field.

# 7. Conclusions

On SCB-Dataset3-S, the distributed split evaluates models on recordings that also appear in training, judging by file names. On new recordings, six unmodified YOLO models lost 7.7 to 8.6 mAP50 points and 15% to 16% of their mAP50-95, a distance larger than any improvement reported for the dataset. On the distributed split, the same models with default settings exceeded almost all published baseline values, varied by up to 1.75 points depending on the seed and produced behaviour counts that changed with the seed even in the best-performing model. For learning analytics to base decisions on such detectors, comparisons should be made on recordings or classrooms that do not appear in training, report variability from several runs and train the baseline in the same pipeline as the proposed model.

# Declaration of Conflicting Interest

The author(s) declared no potential conflicts of interest with respect to the research, authorship, and/or publication of this article.

# Funding

The author(s) declared no financial support for the research, authorship, and/or publication of this article.